\documentclass[trackchanges,twocolumn]{aastex701}
\usepackage{CJK}

\newcommand{\msun}{{\rm M}_\odot}
\newcommand{\rsun}{{\rm R}_\odot}
\newcommand{\zsun}{{\rm Z}_\odot}
\newcommand{\fdir}{./}

\begin{document}
\begin{CJK*}{UTF8}{gbsn}

%%\title{Template \aastex v7.0.1 Article with Examples\footnote{Footnotes can be added to titles}}
\title{A binary's life: Gaia reveals the origin of the first black
  hole--white dwarf binary}

\author[orcid=0000-0002-8461-5517,sname='Tanikawa']{Ataru Tanikawa}
\affiliation{Center for Information Science, Fukui Prefectural University}
\email[show]{tanik@g.fpu.ac.jp}

%%\author[orcid=0000-0003-1579-5937,sname='Tokuno']{Takato Tokuno}
%%\affiliation{Department of Earth and Space Science, The University of Osaka}
%%\email{}

%%\collaboration{all}{The Terra Mater collaboration}

\begin{abstract}

  Gaia Data Release 4 and subsequent follow-up studies have published
  several tens of new dormant black hole (BH) binaries -- hereafter
  ``Gaia BHs'' -- including the first BH-white dwarf (WD) binary, Gaia
  BH21. We examine whether Gaia BH21 is a descendant of any other
  known Gaia BH. Constructing a binary population synthesis model, we
  find that Gaia BH21 can form from a zero-age main-sequence (MS)
  binary through a Gaia BH4-like intermediate stage. Our model matches
  the detection of Gaia BH4 and implies that several dormant BH
  binaries with orbital periods of $\lesssim 10\ {\rm d}$ -- including
  Gaia BH4-like and BH17-like binaries -- may still await discovery
  within $1\ {\rm kpc}$. Because Gaia BH4 and BH17 may form from
  zero-age MS binaries, their companions may show chemical anomalies
  caused by ejecta from BH collapse. Upcoming follow-up observations
  should enable further detections of short-period ($\lesssim 10\ {\rm
    d}$) dormant BH binaries and reveal chemical anomalies in the
  companions of Gaia BH4 and BH17.

\end{abstract}



\section{Introduction}
\label{sec:Introduction}

The Gaia mission has completed an all-sky astrometric and
spectroscopic survey and discovered black hole (BH) binaries that are
faint in X-ray and radio emission, commonly referred to as ``dormant
BHs'' or ``Gaia BHs'' \citep{2023MNRAS.518.1057E, 2023MNRAS.521.4323E,
  2023ApJ...946...79T, 2024A&A...686L...2G, 2026arXiv261204279G,
  2026arXiv261213669J, 2026arXiv261205617E, 2026arXiv261230798E,
  2026arXiv261241239E}. The formation channel of Gaia BHs remains an
open question \citep{2023MNRAS.526..740R, 2024MNRAS.535L..44G,
  2024MNRAS.527.4031T, 2024OJAp....7E..39T, 2025OJAp....8E..79T,
  2024A&A...690A.144I, 2024A&A...688L...2M, 2024ApJ...975L...8L,
  2026A&A...712A.161M, 2024ApJ...965...22D, 2024ApJ...964...83G,
  2024MNRAS.535.3577K, 2024A&A...692A.141K, 2025ApJ...992L..12N,
  2025MNRAS.538..243F, 2026A&A...713A..58M, 2026ApJ..1006...13O}.

Thanks to the growing sample of Gaia BHs, the natures of their
companions are diverse. Most host main-sequence (MS) companions,
whereas several Gaia BHs (e.g., BH2) have red-giant (RG) companions,
two Gaia BHs host subdwarf B (sdB) companions, and three Gaia BHs host
white dwarf (WD) companions, following the classifications of
\cite{2026arXiv261206096F} and \cite{2026arXiv261218671M} for the Gaia
BHs in \cite{2026arXiv261204279G}. This suggests that each binary may
trace a distinct evolutionary stage of Gaia BHs. In particular, Gaia
BH21 -- the first discovered BH-WD binary -- may represent a late
evolutionary state of Gaia BH-like binaries, motivating us to examine
the formation pathway to Gaia BH21 and identify which Gaia BH binary
could be its progenitor. Even after a BH-MS binary forms, the
evolutionary path to Gaia BH21 is nontrivial. Its companion is a
low-mass WD ($\sim 0.37\ \msun$), likely a helium (He) WD
\citep{2013osp..book.....C}, implying that the WD progenitor must have
undergone Roche-lobe overflow and lost its hydrogen envelope before
completing its RG-branch ascent or igniting He in the core
\citep{1995MNRAS.275..828M, 1997ApJ...475..291I, 1998A&A...339..123D,
  2014A&A...571L...3I, 2016A&A...595A..35I}. Several studies have
already proposed formation scenarios for Gaia BH21
\citep{2026arXiv261211142X, 2026arXiv261211420S}; here, we investigate
the evolutionary connection between Gaia BH21 and other Gaia BH
binaries.

In this paper, we show that Gaia BH4-like binaries can be the
progenitors of Gaia BH21-like binaries through isolated binary
evolution. Moreover, we find that Gaia may miss a large number of Gaia
BH4-like binaries. The remainder of this paper is organized as
follows. Section~\ref{sec:Method} describes our method for modeling
binary evolution. Section~\ref{sec:Fate} presents the fates of
individual Gaia BHs. Section~\ref{sec:Population} presents our binary
population synthesis model for forming Gaia BH21-like
binaries. Section~\ref{sec:Discussion} discusses our results and their
implications. Section~\ref{sec:Summary} summarizes our findings.

\section{Method}
\label{sec:Method}

To model binary evolution, we use the BSE code
\citep{2000MNRAS.315..543H, 2002MNRAS.329..897H} with several
modifications. We adopt the stellar wind prescription of
\cite{2010ApJ...714.1217B} together with metallicity-dependent
luminous blue variable winds \citep{2018MNRAS.474.2959G}. Our
supernova prescription follows the rapid model of
\cite{2012ApJ...749...91F} with the moderate pair-instability
supernova model of \cite{2020A&A...640L..20B}. We account for natal
kicks of neutron stars and BHs, drawing the kick velocity from a
single Maxwellian distribution with a one-dimensional dispersion of
$265\ {\rm km~s}^{-1}$ \citep{2005MNRAS.360..974H}. The velocity is
scaled by $1-f_{\rm b}$, where $f_{\rm b}$ is the fallback fraction
\citep{2012ApJ...749...91F}.

Common-envelope evolution is modeled using the $\alpha$ formalism
\citep{1984ApJ...277..355W}. Unless stated otherwise, we adopt a
common-envelope ejection efficiency of $\alpha_{\rm CE}=1$. For the
binding energy parameter of stellar envelopes, $\lambda_{\rm CE}$, we
adopt the prescriptions of \cite{2014A&A...563A..83C}. Although the
BSE code incorporates multiple mass-transfer modes, only
nuclear-timescale mass transfer occurs along the evolutionary path
leading to Gaia BH21-like binaries, and this mass transfer is assumed
to be conservative.

\section{Fate of individual Gaia BHs}
\label{sec:Fate}

We follow the evolution of the Gaia BHs excluding those with sdB or WD
companions and assess which binaries evolve into Gaia BH21-like
binaries -- that is, BH-He WD binaries. We also include the Gaia BHs
reported by \cite{2026arXiv261230798E, 2026arXiv261241239E}. We adopt
the nominal BH masses, companion masses, orbital periods, orbital
eccentricities, and metallicities reported in
\citep{2026arXiv261204279G}, assuming a solar metallicity of $\zsun =
0.02$. We initialize each binary as a pair comprising a BH and a
zero-age MS star. This approximation introduces no major issues even
though the companions have already evolved to some degree. Although
the companions may have accreted mass from the BH progenitors during
an early phase, tracing their subsequent evolution from the
post-accretion mass is more appropriate. Moreover, none of the
companions should currently be undergoing Roche-lobe overflow, which
is precisely why they are referred to as ``dormant.''

\begin{figure}[ht!]
  \plotone{\fdir/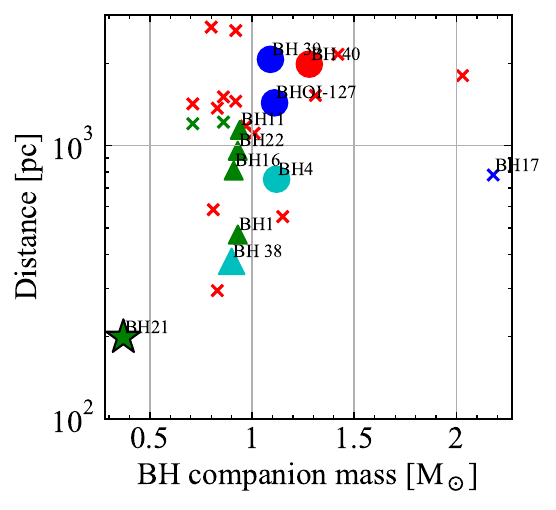}
  \caption{Distance and companion mass of the Gaia BHs excluding BH6
    and BH10, which host sdB companions. The star symbol indicates
    Gaia BH21, and the other marker shapes show the evolutionary fates
    of the companions: circles for He WDs formed within $14\ {\rm
      Gyr}$, triangles for He WDs formed within $20\ {\rm Gyr}$, and
    crosses for carbon-oxygen (CO) WDs. Colors indicate the current
    orbital periods of the Gaia BHs: cyan for periods less than
    $10\ {\rm d}$, blue for $10$ -- $100\ {\rm d}$, green for $100$ --
    $1000\ {\rm d}$, and red for periods greater than $1000\ {\rm d}$.
    For the Gaia BHs reported by \cite{2026arXiv261230798E,
      2026arXiv261241239E}, only those that evolve into BH-He WD
    binaries are plotted. \label{fig:census}}
\end{figure}

Figure \ref{fig:census} shows the fates and current parameters of the
Gaia BHs. For the Gaia BHs reported by \cite{2026arXiv261230798E,
  2026arXiv261241239E}, only those that evolve into BH-He WD binaries
are plotted. Gaia BH4, BH39, BH40, and BHOI-127 evolve into Gaia
BH21-like binaries within $14\ {\rm Gyr}$. Gaia BH1, BH11, BH16, BH22,
and BH38 could become Gaia BH21-like binaries, although this requires
$\sim 20\ {\rm Gyr}$. The remaining Gaia BHs evolve into BH-CO WD
binaries or remain BH-MS binaries.

These results imply that forming Gaia BH21-like binaries imposes two
criteria on their progenitor binaries. First, the companions must have
masses large enough to complete their evolution within a Hubble
time. Second, the orbital periods must be short enough to strip the
hydrogen envelopes of the companions before they finish the RG-branch
phase. The orbital-period threshold decreases as the companion mass
increases because the duration of Roche-lobe overflow during the RG
phase becomes shorter for more massive companions. This explains why
Gaia BH17 does not evolve into a Gaia BH21-like binary, even though
its orbital period ($\sim 20\ {\rm d}$) is relatively short compared
with those of other Gaia BHs. Gaia BH40 evolves into a BH-He WD binary
despite having an orbital period of $\sim 2000\ {\rm d}$.  This is
because its eccentricity is very high ($\sim 0.996$), yielding a very
small pericenter distance ($\sim 3\ \rsun$).

We assess whether Gaia BH1, BH11, BH16, and BH22 can be Gaia BH21-like
progenitors. Although Gaia BH1, BH11, BH16, and BH22 do not evolve
into Gaia BH21-like binaries within a Hubble time, we provisionally
assume that they evolve over $\sim 10\ {\rm Gyr}$ because our
stellar-evolution models may contain systematic errors in stellar
lifetimes. The He WD in Gaia BH21 maintains its current luminosity for
$\sim 3\ {\rm Gyr}$ \citep{2009ApJ...699...40S,
  2025A&A...699A.280A}. Adopting $10\ {\rm Gyr}$ for the Galactic disk
lifetime, the number density of Gaia BH21-like binaries is $3 \times
10^{-8}\ {\rm pc}^{-3}$, whereas those of Gaia BH1-, BH11-, BH16-, and
BH22-like binaries are $2 \times 10^{-9}\ {\rm pc}^{-3}$ or $6 \times
10^{-10}\ {\rm pc}^{-3}$. We compute the number density of Gaia
BH21-like binaries using the distance of Gaia BH21 ($295\ {\rm pc}$),
and those of Gaia BH1-, \mbox{BH11-,} BH16-, and BH22-like binaries
using the distances of Gaia BH1 ($473\ {\rm pc}$) and Gaia BH11
($1141\ {\rm pc}$). We find that the number density of Gaia BH21-like
binaries is much higher than those of Gaia BH1-, BH11-, BH16-, and
BH22-like binaries. Although the Gaia survey may be incomplete, these
systems share similar orbital periods ($100$ -- $1000\ {\rm d}$), and
Gaia BH21 is fainter than the others. Thus, the true number density of
Gaia BH21-like binaries may be even higher than estimated
above. Ultimately, Gaia BH1-, BH11-, BH16-, and BH22-like binaries are
unlikely to be the progenitors of Gaia BH21-like binaries.

We divide the remaining Gaia BHs that evolve into BH-He WD binaries
into two groups based on their orbital eccentricities: the first group
comprises Gaia BH39, BH40, and BHOI-127 (high eccentricities), and the
second comprises Gaia BH4 and BH38 (low eccentricities). We estimate
the number density of the first group. The distances to Gaia BH39,
BH40, and BHOI-127 are $\sim 2000$, $2000$, and $1400\ {\rm pc}$, and
their lifetimes are $8$, $5$, and $7\ {\rm Gyr}$. Thus, their number
density is at most $1.7 \times 10^{-10}\ {\rm pc}^{-3}$, which is much
smaller than that of Gaia BH21. Moreover, similarly to Gaia BH1, BH11,
BH16, and BH22, their orbital periods are comparable to that of Gaia
BH21, so their detectability should likewise be
comparable. Consequently, they are also unlikely to be the progenitors
of Gaia BH21-like binaries.

For the second group, we examine Gaia BH4, which has a distance of
$753\ {\rm pc}$ and a lifetime of $\sim 7\ {\rm Gyr}$, corresponding
to a number density of $8 \times 10^{-10}\ {\rm pc}^{-3}$. If the
lifetime of Gaia BH38 is reduced to $10\ {\rm Gyr}$, its number
density is $4.4 \times 10^{-9}\ {\rm pc}^{-3}$. Their combined number
density is still much lower than that of Gaia BH21-like
binaries. However, the completeness of Gaia BH4-like and BH38-like
binaries is likely low. According to \cite{2026arXiv261230798E}, the
completeness of BH binaries with orbital periods of $1$ -- $10\ {\rm
  d}$ is nearly zero beyond $500\ {\rm pc}$. Unlike other Gaia BH
binaries discovered through astrometric surveys, Gaia BH4 was
identified via a spectroscopic survey. Because Gaia BH4 has a short
orbital period -- and thus a small separation -- it is difficult to
detect via Gaia astrometry. Moreover, its short period ($\sim 2\ {\rm
  d}$) is poorly matched to the Gaia observing cadence ($\sim 60\ {\rm
  d}$). This is similar to Gaia BH38. A large population of Gaia
BH4-like and BH38-like binaries may therefore remain undiscovered
within $\sim 1\ {\rm kpc}$, making Gaia BH4 a promising progenitor
candidate for Gaia BH21.

We investigate the formation process of Gaia BH21 under the working
hypothesis that Gaia BH4 and BH38 are progenitors of Gaia
BH21. Because Gaia BH4 and BH38 can form through isolated binary
evolution given their relatively short orbital periods ($\sim 1$ --
$2\ {\rm d}$), we focus on Gaia BH21 formation via isolated binary
evolution. Note that Gaia BH1, BH11, BH16, BH22, BH39, BH40, and
BHOI-127 may not originate from isolated binary evolution, given their
high orbital eccentricities \cite[e.g.,][]{2024MNRAS.527.4031T}.

In the next section, we trace the evolutionary pathway from zero-age
MS binaries through Gaia BH4-like binaries to Gaia BH21-like
binaries. We also construct a binary population synthesis model to
estimate the numbers of Gaia BH4-like and BH21-like binaries for
comparison with the Gaia observational results. Although both Gaia BH4
and BH38 may be progenitors of Gaia BH21-like binaries, we adopt Gaia
BH4 as the representative progenitor of Gaia BH21, because Gaia BH4
can evolve into a BH-He WD binary within a Hubble time.

\section{Population synthesis model}
\label{sec:Population}

We construct a binary population synthesis model with the following
initial conditions. The initial mass function (IMF) of the primary
stars follows the Kroupa model \citep{2001MNRAS.322..231K} between
$0.08$ and $150\ \msun$. We adopt the Sana model
\citep{2012Sci...337..444S} for the distributions of mass ratios,
orbital periods, and orbital eccentricities, except that the mass
ratio ranges from $0.01$ to $1$. The binary fraction is $0.5$. We
assume a constant star formation rate of $2\ \msun\ {\rm yr}^{-1}$ in
the Milky Way (MW) disk over $10\ {\rm Gyr}$
\citep{2022ApJ...941..162E}, with a metallicity fixed at $Z = 0.02$ --
the solar metallicity -- unless stated otherwise. We neglect star
formation prior to $10\ {\rm Gyr}$ as well as in the Galactic bulge
and halo.

\begin{figure*}[ht!]
  \plotone{\fdir/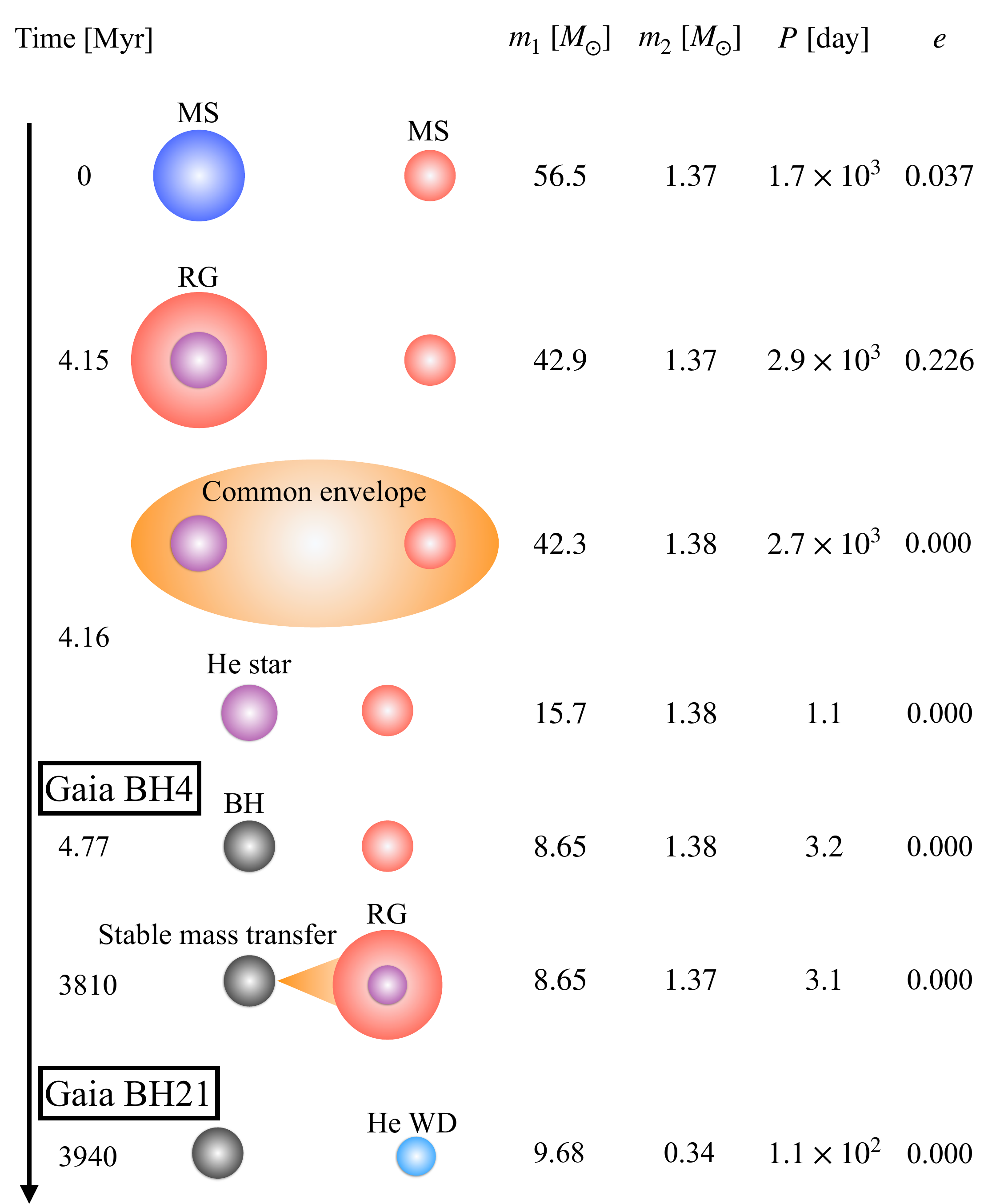}
  \caption{Typical formation pathway from a progenitor binary through
    a Gaia BH4-like system to a Gaia BH21-like system. Initially, the
    MS-MS binary has a relatively long orbital period of $1.7 \times
    10^3\ {\rm d}$. When the BH progenitor fills its Roche lobe, the
    binary undergoes common-envelope evolution, which shrinks the
    orbit to a period of $1.1\ {\rm d}$.  Subsequently, the BH
    progenitor forms a BH, at which point a Gaia BH4-like system
    emerges. Thereafter, the He WD progenitor evolves into an RG star
    and fills its Roche lobe. The binary then undergoes stable mass
    transfer, expanding its orbit to a period of $110\ {\rm
      d}$. Finally, the He WD progenitor becomes a He WD, and the
    system can be observed as a Gaia BH21-like binary.
    \label{fig:picture}}
\end{figure*}

Figure \ref{fig:picture} illustrates the typical formation pathway
from a progenitor binary through a Gaia BH4-like system to a Gaia
BH21-like system. The initial binary has a very low mass ratio because
the more and less massive components eventually evolve into a BH and a
He WD, respectively, and it has a long orbital period of $\gtrsim
10^3\ {\rm d}$. After several Myr, the BH progenitor evolves into an
RG star, fills its Roche lobe, and drives common-envelope
evolution. This common-envelope phase shrinks the orbit from a period
of $\gtrsim 10^3\ {\rm d}$ to $\gtrsim 1\ {\rm d}$. Simultaneously,
the BH progenitor loses its hydrogen envelope and becomes a He star,
which subsequently collapses into a BH. Because the star loses a small
amount of mass during the collapse, the orbital period increases
slightly to $\sim 3\ {\rm d}$. Note that the He star loses $\sim
6\ \msun$ via stellar winds and only $\lesssim 1\ \msun$ during
collapse. This BH-MS binary has a long lifetime of $\sim 3\ {\rm Gyr}$
and can therefore be observed as a Gaia BH4-like system.  Thereafter,
the He WD progenitor evolves into an RG star, fills its Roche lobe,
and undergoes stable mass transfer. During this mass-transfer phase,
the RG star loses its hydrogen envelope prior to helium ignition, and
the orbital period lengthens to $\gtrsim 10^2\ {\rm d}$. Finally, the
system evolves into a BH-He WD binary, observable as a Gaia BH21-like
system. Both Gaia BH4-like and BH21-like binaries acquire nearly
circular orbits -- zero eccentricity in our model -- owing to binary
interactions, which is broadly consistent with the small
eccentricities of Gaia BH4 and BH21 ($0.031$ and $0.03$,
respectively).

\begin{deluxetable}{ccccccc}
  \tablewidth{0pt}
  \tablecaption{Summary of the present-day numbers of BH binaries in
    the MW disk across different values of $\alpha_{\rm CE}$ and
    $Z$. \label{tab:alpha_ce}}
  \tablehead{
  $\alpha_{\rm CE}$ & $Z$ & BH21     & BH4      & BH17      & Others   & BH-RG \\
                    &     & [$10^3$] & [$10^3$] & [$10^3$]  & [$10^3$] & [$10$]}
  \startdata
  1    & 0.02 & 1.5  & 2.5   & 0.60 & 1.6  & 9.9 \\
       & 0.01 & 3.2  & 4.9   & 1.0  & 2.6  & 47  \\
  3    & 0.02 & 0.90 & 2.0   & 0.63 & 1.8  & 4.4 \\
       & 0.01 & 2.4  & 4.5   & 1.1  & 2.9  & 22  \\
  0.3  & 0.02 & 0.49 & 0.18  & 0.15 & 0.11 & 16  \\
       & 0.01 & 0.72 & 0.27  & 0.15 & 0.19 & 24 \\
  \enddata
  \tablecomments{All listed systems have orbital periods of
    $<1000\ {\rm d}$. BH21, BH4, and BH17 denote Gaia BH21-, BH4-, and
    BH17-like binaries; others are BH-MS binaries without mass
    transfer; and BH-RG denotes BH-RG systems undergoing mass
    transfer.}
\end{deluxetable}

\begin{figure}[ht!]
  \plotone{\fdir/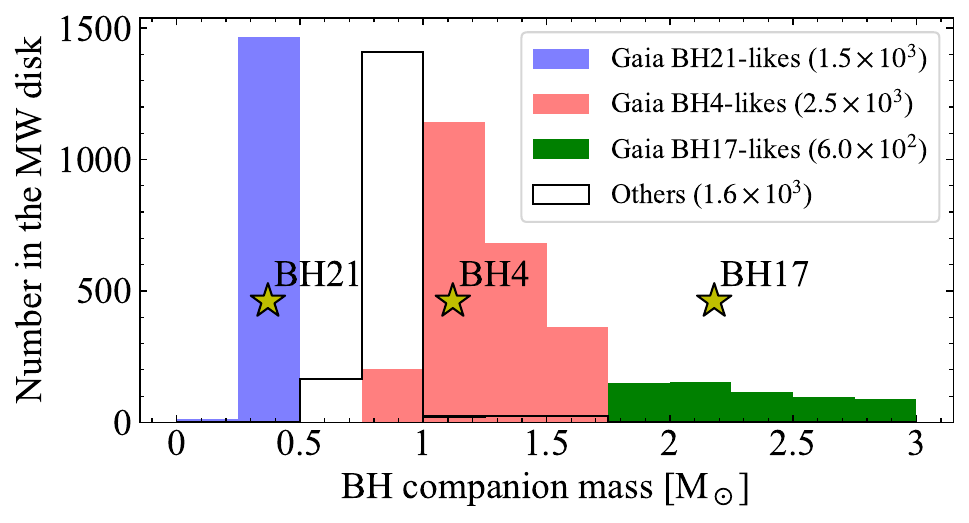}
  \plotone{\fdir/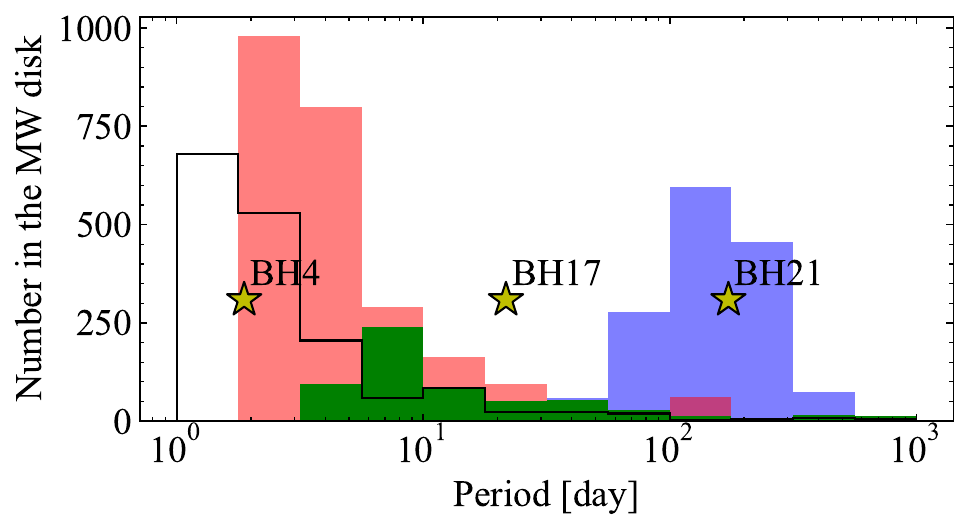}
  \caption{Number distributions of companion masses and orbital
    periods of Gaia BH21-like, BH4-like (progenitors of Gaia BH21-like
    systems), BH17-like, and other BH binaries in the present-day MW
    disk. The total number of each population in the MW disk is
    indicated in the legend. The companion masses and orbital periods
    of Gaia BH4, BH17, and BH21 are also shown. BH-RG systems are
    omitted because of their small number. \label{fig:synthetic}}
\end{figure}

We calculate the numbers of five types of BH binaries in the
present-day MW disk (see Table \ref{tab:alpha_ce}). Figure
\ref{fig:synthetic} shows the distributions of their companion masses
and orbital periods, excluding BH-RG systems because of their small
number. Most of these BH binaries -- except for Gaia BH21-like systems
(i.e., BH-He WD binaries) -- have orbital periods of $\lesssim
100\ {\rm d}$. Thus, Gaia BHs other than Gaia BH21, BH4, and BH17
cannot form in our binary population synthesis model. Although Gaia
BH17 is not the main focus of this paper, we examine it as carefully
as Gaia BH21 and BH4 to validate the model.

The details of the five types of BH binaries are as follows.
\begin{itemize}
\item Gaia BH21-like binaries (see blue histograms in Figure
  \ref{fig:synthetic}). Their total number is $\sim 1.5 \times
  10^3$. Their companions are He WDs with masses of $0.3$ --
  $0.5\ \msun$, and their orbital periods peak around $\sim 200\
  {\rm d}$, which matches Gaia BH21 closely.
\item Gaia BH4-like binaries -- progenitors of Gaia BH21-like
  binaries -- (see red histograms). Their total number is $\sim
  2.5 \times 10^3$. Their companions have masses of $\sim 1\
  \msun$, and their orbital-period distribution peaks at $\sim 2\
  {\rm d}$. They are not currently undergoing mass transfer. These
  properties resemble those of Gaia BH4. Their companion masses
  must be greater than $\sim 1\ \msun$ to evolve into WDs within a
  Hubble time. The orbital-period distribution drops sharply to
  zero at $\lesssim 2\ {\rm d}$ because binaries with orbital
  periods of $\lesssim 2\ {\rm d}$ are lost to mergers during
  common-envelope evolution.
\item Gaia BH17-like binaries (see green histograms). Their total
  number is $6.0 \times 10^2$. They do not evolve into Gaia
  BH4-like binaries, and their companions evolve into WDs other
  than He WDs because they finish their RG phases before their
  hydrogen envelopes are completely stripped. Although we impose an
  upper limit of $3\ \msun$ on their companion masses, their
  number increases by at most $50\%$ if this limit is removed.
\item Other dormant BH-MS binaries (see unfilled histograms). There
  are $\sim 1.6 \times 10^3$ such systems. Most of their companions
  do not evolve into WDs within a Hubble time owing to their low
  masses ($\lesssim 0.8\ \msun$). The remainder evolve into WDs
  other than He WDs, but fall outside the definition of Gaia
  BH17-like binaries.
\item BH-RG systems undergoing stable mass transfer -- the
  intermediate phase between Gaia BH4- and Gaia BH21-like
  binaries. These systems are omitted from Figure
  \ref{fig:synthetic} because their total number is small ($\sim
  99$), reflecting their short lifetimes.
\end{itemize}

Based on the above results, we estimate the numbers of Gaia
BH21-, BH4-, and BH17-like binaries within the distances of Gaia
BH21, BH4, and BH17 ($N_{\rm BH21,<300pc}$, $N_{\rm BH4,<750pc}$,
and $N_{\rm BH17,<780pc}$, respectively). These are given by
\begin{eqnarray}
  \displaystyle && N_{\rm BH21,<300pc} \sim \nonumber \\
  && 1.4 \left( \frac{N_{\rm BH21,MW}}{1500} \right) \left(
  \frac{D_{\rm BH21}}{300\ {\rm pc}} \right)^2 \left( \frac{R_{\rm
      MW}}{10\ {\rm kpc}} \right)^{-2} \left( \frac{\dot{M}_{\rm MW}}{2\
    \msun\ {\rm yr}^{-1}} \right), \nonumber \\
\end{eqnarray}
\begin{eqnarray}
  \displaystyle && N_{\rm BH4,<750pc} \sim \nonumber \\
  && 14 \left( \frac{N_{\rm BH4,MW}}{2500} \right) \left(
  \frac{D_{\rm BH4}}{750\ {\rm pc}} \right)^2 \left( \frac{R_{\rm
      MW}}{10\ {\rm kpc}} \right)^{-2} \left( \frac{\dot{M}_{\rm MW}}{2\
    \msun\ {\rm yr}^{-1}} \right), \nonumber \\
\end{eqnarray}
and
\begin{eqnarray}
  \displaystyle && N_{\rm BH17,<780pc} \sim \nonumber \\
  && 3.7 \left( \frac{N_{\rm BH17,MW}}{600} \right) \left(
  \frac{D_{\rm BH17}}{780\ {\rm pc}} \right)^2 \left( \frac{R_{\rm
      MW}}{10\ {\rm kpc}} \right)^{-2} \left( \frac{\dot{M}_{\rm MW}}{2\
    \msun\ {\rm yr}^{-1}} \right), \nonumber \\
\end{eqnarray}
where $N_{\rm BH21,MW}$, $N_{\rm BH4,MW}$, and $N_{\rm BH17,MW}$ are
the numbers of Gaia BH21-, BH4-, and BH17-like binaries in the MW
disk; $D_{\rm BH21}$, $D_{\rm BH4}$, and $D_{\rm BH17}$ are the
distances to Gaia BH21, BH4, and BH17; and $R_{\rm MW}$ and
$\dot{M}_{\rm MW}$ are the radius and star formation rate of the
MW disk. In addition, we estimate the numbers of other BH-MS
binaries without mass transfer and BH-RG systems undergoing mass
transfer within $1\ {\rm kpc}$ ($N_{\rm other,<1kpc}$ and
$N_{\rm BH-RG,<1kpc}$) in the same way:
\begin{eqnarray}
  \displaystyle && N_{\rm other,<1kpc} \sim \nonumber \\
  && 16 \left( \frac{N_{\rm other,MW}}{1600} \right) \left(
  \frac{D}{1\ {\rm kpc}} \right)^2 \left( \frac{R_{\rm MW}}{10\
      {\rm kpc}} \right)^{-2} \left( \frac{\dot{M}_{\rm MW}}{2\
      \msun\ {\rm yr}^{-1}} \right), \nonumber \\
\end{eqnarray}
and
\begin{eqnarray}
  \displaystyle && N_{\rm BH-RG,<1kpc} \sim \nonumber \\
  && 0.99 \left( \frac{N_{\rm BH-RG,MW}}{99} \right) \left(
  \frac{D}{1\ {\rm kpc}} \right)^2 \left( \frac{R_{\rm MW}}{10\
      {\rm kpc}} \right)^{-2} \left( \frac{\dot{M}_{\rm MW}}{2\
      \msun\ {\rm yr}^{-1}} \right). \nonumber \\
\end{eqnarray}

The estimated number of Gaia BH21-like binaries matches the detection
of Gaia BH21. On the other hand, Gaia BH4-like, BH17-like, and other
BH-MS binaries appear overproduced. This discrepancy stems from their
orbital periods: most of them, including Gaia BH17-like binaries, have
orbital periods of $<10\ {\rm d}$, which is poorly matched to Gaia's
observational cadence ($\sim 60\ {\rm d}$). Alternatively, these BH
binaries may still await discovery.

Finally, we consider BH-RG systems undergoing stable mass
transfer. Such systems may be observed as BH low-mass X-ray binaries
(LMXBs). Our results indicate that their expected number within
$1\ {\rm kpc}$ is $\sim 0.99$. Given the low duty cycle of BH LMXBs
\citep{2024A&A...690A..87K}, this is consistent with the observation
that BH LMXBs have been detected beyond $1\ {\rm kpc}$.

\section{Discussion}
\label{sec:Discussion}

In our binary population synthesis model, few Gaia BH1-like binaries
form with orbital periods of $\sim 100$ -- $\sim 4000\ {\rm d}$, which
is consistent with the results of \cite{2024MNRAS.527.4031T}. Such
Gaia BHs may form through dynamical capture in star clusters
\citep{2023MNRAS.526..740R, 2024MNRAS.527.4031T, 2024OJAp....7E..39T,
  2024ApJ...965...22D, 2024A&A...688L...2M, 2026A&A...712A.161M,
  2025MNRAS.538..243F, 2026arXiv261222684T}. We do not produce Gaia
BH3-like binaries with orbital periods of $\gtrsim 4000\ {\rm
  d}$. Note that Gaia BH3 may form through isolated binary evolution
\citep{2024OJAp....7E..38E, 2024A&A...690A.144I}, even though it
resides in the ED-2 stream -- a tidally disrupted star cluster
\citep{2024A&A...687L...3B}.  This discrepancy between those studies
and our results arises because BH progenitors in our models expand
more ($\sim 10^3\ \rsun$) than those in the two cited studies,
undergoing common-envelope evolution in wider binaries.

If dormant BH binaries with orbital periods of $\lesssim 100\ {\rm d}$
and $\sim 100$ -- $\sim 4000\ {\rm d}$ form through isolated binary
evolution and dynamical capture, respectively, the following
implications arise. \cite{2020PASJ...72...45S} argued that companions
are polluted by ejecta during BH collapse if Gaia BHs form through
isolated binary evolution. By contrast, this does not occur for
dynamical capture in star clusters, because BHs capture their
companions after collapse.  This is consistent with the absence of
reported chemical anomalies in the luminous companions of Gaia BH1 and
BH2 \citep{2023MNRAS.518.1057E, 2023MNRAS.521.4323E}. Gaia BH3
likewise shows no chemical anomaly \citep{2024A&A...686L...2G}, so its
formation could involve dynamical capture; alternatively, its luminous
companion may have escaped pollution owing to the wide separation of
the system even under isolated binary evolution. Because Gaia BH4 and
BH17 have orbital periods of $\lesssim 100\ {\rm d}$, they may form
through isolated binary evolution and exhibit chemical anomalies.

The formation pathway from Gaia BH4 to Gaia BH21 (see Figure
\ref{fig:picture}) carries an uncertainty associated with
common-envelope evolution triggered by Roche-lobe overflow of the BH
progenitor. Because the BH progenitor is much more massive than the He
WD progenitor, common-envelope evolution is expected to set in
\citep[but see][]{2026A&A...713A..58M}. However, the envelope-ejection
efficiency $\alpha_{\rm CE}$ remains uncertain.  We therefore test
$\alpha_{\rm CE} = 0.3$ and $3$. As shown in Table \ref{tab:alpha_ce},
the number of Gaia BH21-like binaries decreases by only a factor of
$3$, which corresponds to $\sim 0.5$ within the distance of Gaia BH21
($300\ {\rm pc}$). This remains consistent with the Gaia
observations. If we include a metal-poor ($Z = 0.01$) contribution,
the expected number within $300\ {\rm pc}$ improves further toward
$\sim 1$, in better agreement with the observed detection. Although
the numbers of the other populations also decrease, this is not
problematic because they were originally overproduced.

In our binary evolution model, when a He WD progenitor fills its Roche
lobe, it initiates stable mass transfer onto a BH (see Figure
\ref{fig:picture}). Because the donor mass (the He WD progenitor) is
much smaller than the accretor mass (the BH), stable mass transfer is
relatively robust. However, the mass loss from the system during
stable mass transfer remains uncertain. Note that conservative mass
transfer is assumed in the fiducial results above. Nevertheless, we
find that our results remain unchanged even if all transferred mass is
lost from the system during stable mass transfer.

\section{Summary}
\label{sec:Summary}

We construct a binary population synthesis model and investigate the
formation pathways of Gaia BHs. We find that Gaia BH21, BH4, BH38, and
BH17 can form through isolated binary evolution, and that Gaia
BH4-like (as well as BH38-like) binaries can serve as progenitors of
Gaia BH21, the first known BH-WD binary.  These results are largely
insensitive to uncertainties in both common-envelope evolution and
stable mass transfer.

Our findings imply two testable predictions. First, additional Gaia
BH4-like (as well as BH38-like) and BH17-like binaries should be
detected, along with dormant BH-MS binaries with orbital periods of
$\lesssim 10\ {\rm d}$ that do not evolve into Gaia BH4-like
binaries. Second, high-resolution spectroscopy of Gaia BH4 and BH17
should reveal chemical anomalies caused by ejecta from BH
formation. Both predictions can be tested with upcoming follow-up
observations.

\begin{acknowledgments}
  A.T. thanks K. El-Badry for fruitful advice on the completeness
  of the Gaia BH survey. This work was supported in part by JSPS
  KAKENHI grant Nos. 24K07040 and 25K01035 (A.T.). A.T. also
  acknowledges support from the Step-up program at Fukui
  Prefectural University.

  We acknowledge the Gaia data provided by ESA and processed by the
  Gaia Data Processing and Analysis Consortium (DPAC)
  \citep{2016A&A...595A...1G, 2026arXiv261206191G}. National
  institutions fund DPAC, notably those participating in the Gaia
  Multilateral Agreement.

  During the preparation of this work, the author used Gemini to check
  grammar and improve readability.

\end{acknowledgments}

\begin{contribution}
  A. Tanikawa analyzed the data, performed the numerical simulations,
  created the figures, and led the writing of the manuscript.
\end{contribution}

%%\bibliography{natbib}{}
%%\bibliographystyle{aasjournalv7}

\end{CJK*}
\end{document}